\documentclass[a4paper,11pt]{article}

\usepackage{amsmath} 
\newif\ifDraft
  \Drafttrue

\usepackage{hyperref}
\usepackage{graphicx}
\usepackage{url}
\usepackage{enumerate}
\usepackage{xcolor}
\usepackage{framed}
\usepackage{amsthm}
\usepackage{amsmath}
\usepackage{mathtools}
\usepackage{xspace}
\usepackage{wrapfig}
\usepackage{lipsum}
\usepackage{algorithm}
\usepackage[noend]{algpseudocode}
\usepackage{bm} 
\usepackage{caption}

\ifDraft
\newcommand{\benjamin}[1]{{\color{red}\#\#{(B:)\footnotesize{ #1 }}\#\#}}
\newcommand{\nodari}[1]{{\color{blue}\#\#{(N:)\footnotesize{ #1 }}\#\#}}
\newcommand\todo[1]{{\color{orange} TODO: #1}}
\else
\newcommand{\benjamin}[1]{}
\newcommand{\nodari}[1]{}
\newcommand\todo[1]{}
\fi

\newcommand{\dhat}{\hat{\mathbf{d}}}
\newcommand{\mb}[1]{\mathbf{#1}}
\newcommand{\ve}[1]{\overrightarrow{#1}}
\newcommand{\p}{\mathcal{P}}

\algrenewcommand\algorithmicrequire{\textbf{Input:}}
\algrenewcommand\algorithmicensure{\textbf{Output:}}
\algrenewcommand\algorithmiccomment[1]{\hfill \{\emph{#1}\}}

\usepackage[T1]{fontenc}
\usepackage{lmodern}
\usepackage[hmargin=28mm,top=28mm,bottom=29mm,footskip=13mm]{geometry}
\usepackage{amssymb}
\usepackage{cite}
\usepackage{xurl}
\usepackage{microtype}

\hypersetup{hidelinks,bookmarksnumbered}
\newtheorem{theorem}{Theorem}
\newtheorem{lemma}[theorem]{Lemma}

\Draftfalse
\renewcommand{\benjamin}[1]{}
\renewcommand{\nodari}[1]{}
\renewcommand{\todo}[1]{}

\newcommand{\papertitle}{Optimal Coreset for Approximate Farthest-Neighbor Queries in a Simple Polygon}
\newcommand{\firstauthor}{Benjamin Banilower}
\newcommand{\secondauthor}{Nodari Sitchinava}
\newcommand{\affiliation}{University of Hawaii at Manoa, Hawaii, USA}
\newcommand{\firstemail}{bbanilow@hawaii.edu}
\newcommand{\secondemail}{nodari@hawaii.edu}
\newcommand{\paperkeywords}{Farthest-neighbor queries, polygons, geodesic distance, coreset}

\title{\papertitle}
\author{\firstauthor\qquad\secondauthor}
\date{}
\hypersetup{
    pdftitle={\papertitle},
    pdfauthor={\firstauthor\space and \secondauthor},
    pdfkeywords={\paperkeywords},
    pdfsubject={Geodesic farthest-neighbor queries in simple polygons},
    pdfcreator={LaTeX}
}

\makeatletter
\renewcommand{\maketitle}{%
  \begingroup\centering
  {\fontsize{17.3pt}{21pt}\selectfont\bfseries\@title\par}
  \vspace{17pt}
  {\large\@author\par}
  \vspace{4pt}
  {\small\affiliation\par}
  \vspace{1pt}
  {\small\href{mailto:\firstemail}{\texttt{\firstemail}}\quad
    \href{mailto:\secondemail}{\texttt{\secondemail}}\par}
  \endgroup
  \vspace{5pt}}
\makeatother

\begin{document}

\maketitle
\begin{abstract}
  Let $\mathcal P$ be a simple polygon, and let $P$ be a finite, nonempty set of points in $\mathcal P$. We prove that, for every $0<\varepsilon<1$, there exists a subset $C\subseteq P$ of size $O(\varepsilon^{-1/2})$ such that, for every query point $q\in\mathcal P$, the geodesic distance from $q$ to its farthest neighbor in $C$ is at least $(1-\varepsilon)$ times the geodesic distance to its farthest neighbor in $P$. This improves the $O(\varepsilon^{-2})$ coreset size bound of de Berg and Theocharous~[SoCG'24]. The size bound is independent of both the number of input points and the number of polygon vertices. We also prove a matching $\Omega(\varepsilon^{-1/2})$ lower bound, even when $\mathcal P$ is a square.

\end{abstract}


\section{Introduction}
\label{sec:introduction}

\subsection{Problem Statement}
A \emph{farthest-neighbor query} asks for an input point at maximum distance from a given query point. In a simple polygon, distances are measured along the shortest paths contained in the polygon. We study how to select a small coreset of the input points that approximates the farthest-neighbor distance for every query position in the polygon.

Let $\mathcal P\subseteq\mathbb R^2$ be the closed region bounded by a simple polygon, and let $P\subseteq\mathcal P$ be a finite, nonempty set of $n$ input points. For $u,v\in\mathcal P$, a shortest path from $u$ to $v$ within $\mathcal P$ is called a \emph{geodesic}. We denote such a path by $\pi(u,v)$. Its Euclidean length $\|\pi(u,v)\|$ is the geodesic distance between $u$ and $v$. A query point $q$ may lie anywhere in $\mathcal P$. A farthest neighbor of $q$ is a point $p\in P$ that maximizes $\|\pi(q,p)\|$. For $0<\varepsilon<1$, we seek a nonempty subset $C\subseteq P$ such that
\begin{align*}
\max_{c\in C}\|\pi(q,c)\|
&\geq(1-\varepsilon)\max_{p\in P}\|\pi(q,p)\| \qquad\text{for every }q\in\mathcal P
\end{align*}
Such a set $C$ is called an \emph{$\varepsilon$-coreset} for farthest-neighbor queries.

\subsection{Related Work}
Exact farthest-neighbor queries in a simple polygon can be answered using the geodesic farthest-point Voronoi diagram~\cite{aronov-fortune-wilfong1993,wang2023}. Our question concerns how many input sites must be retained when approximation is allowed.

In Euclidean space, when paths are not restricted to a polygon, all shortest paths between points are straight line segments. The same holds when paths are restricted to a convex polygon.
In this setting, small subsets preserving directional width provide a useful comparison. Agarwal, Har-Peled, and Varadarajan~\cite{agarwal-harpeled-varadarajan2004} show that, in fixed dimension $d$, an $\varepsilon$-kernel of size $O(\varepsilon^{-(d-1)/2})$ exists. An $(\varepsilon/2)$-kernel is an $\varepsilon$-coreset for farthest-neighbor queries: the loss in the direction of a farthest site is at most $(\varepsilon/2)\operatorname{diam}(P)$, while every farthest-neighbor distance is at least $\operatorname{diam}(P)/2$. Thus the Euclidean plane admits coresets of size $O(\varepsilon^{-1/2})$. \footnote{Section~\ref{sec:convex} reviews the construction of Agarwal, Matou\v{s}ek, and Suri~\cite[Section~4]{agarwal-matousek-suri1992}. It achieves the same planar bound by selecting a point of maximum projection in each sampled direction, independently of the query points. This construction also motivates our approach for simple polygons.}

In a recent preprint, Park and Vigneron~\cite{park2026} study this problem in hyperbolic space of constant dimension $d$. They prove an $O(\varepsilon^{-(d-1)/2})$ upper bound and a matching lower bound for the size of the coreset. In dimension two, this matches the bound for the Euclidean plane.

De Berg and Theocharous~\cite{deberg-theocharous} initiated the study of the problem when $\mathcal P$ is an arbitrary simple polygon. They construct a fixed subset of $O(\varepsilon^{-2})$ sites that approximates the farthest-neighbor distance for every query in the polygon. This bound is independent of both the number of sites and the number of polygon vertices.

Subsequent work gives other bounds under different geometric assumptions. De Berg, Bose, and Theocharous~\cite{deberg-bose-theocharous2026} obtain an $O(\varepsilon^{-1})$-size coreset for a specific class of simple polygons satisfying an $(\alpha,\beta)$-coverage condition, with $\alpha$ and $\beta$ fixed. Kluk, Le, Nadara, Pilipczuk, Tierno, and Vinayak~\cite{kluk-le-nadara-pilipczuk-tierno-vinayak2026} prove a polynomial bound in $1/\varepsilon$ for shortest-path metrics of edge-weighted planar graphs and extend it to polygonal domains with holes. This establishes a size bound independent of the input complexity in a broader class of domains. 

\subsection{Our Contribution}
De Berg and Theocharous left open the question of whether their $O(\varepsilon^{-2})$ bound on the coreset size in a simple polygon can be improved. In this paper we answer this question by constructing an $\varepsilon$-coreset of size $O(\varepsilon^{-1/2})$. The size bound is independent of both the number of input points and the number of vertices of the polygon. We also give a matching $\Omega(\varepsilon^{-1/2})$ lower bound, even when the polygon is a square. Thus our bound on the coreset size is optimal up to a constant factor. We express the planar selection rule of Agarwal, Matou\v{s}ek, and Suri~\cite{agarwal-matousek-suri1992} in terms of distance profiles and extend it to simple polygons.

\subsection{Outline of Our Approach}
To get the intuition for our approach, consider the case when polygon $\mathcal{P}$ is convex. Then all shortest paths between a query $q$ and points in $P$ are straight line segments and distances are Euclidean.
W.l.o.g., let the diameter of $P$ lie on the $x$-axis (otherwise, perform a rotation and translation of the coordinate system).

Consider an arbitrary unit vector $\dhat = (\cos \phi, \sin \phi)$.\footnote{Throughout this paper, given any point $u \in \mathbb{R}^2$, we denote the vector from the origin to $u$ by $\mb{u}$ and a vector from point $u$ to point $v$ by $\ve{uv}$.}
Observe that in the setting when $\p$ is convex, given two points $q$ and $p$, the smaller is the angle between $\ve{qp}$ and $\dhat$, the closer is the dot-product $\dhat \cdot \ve{qp}$ to the Euclidean distance $\|\pi(q,p)\|$.
To find an $\varepsilon$-coreset of $P$ when $\p$ is convex, it is sufficient to choose $O(\varepsilon^{-1/2})$ equally spaced unit vectors $\dhat_j$ and, for each $\dhat_j$, add a point $p \in P$ of maximum projection in that direction to the coreset.

In Section~\ref{sec:convex} we present an alternate way to express these projections, as follows.
Let the \emph{Euclidean distance profile} of any point $u=(a,b)$ be the function $F_u: \mathbb{R} \rightarrow \mathbb{R}$ that measures the Euclidean distance from $u$ to all points on the $x$-axis, i.e., $F_u(t) = \sqrt{(t-a)^2+b^2}$ for all $t \in \mathbb{R}$.
For $0<\phi<\pi$ and any point $u$ with a positive $y$ coordinate, we show that the dot-product $\dhat \cdot \mb{u}$ is equal to the $y$-intercept of the line with slope $\cos(\pi - \phi)= -\cos\phi$ that is tangent to $F_u(t)$. Thus, for a particular upward direction $\dhat_j$, choosing $p$ from the input points above the axis to maximize the value of the $y$-intercept of the tangent to $F_p(t)$ of slope $\cos(\pi-\phi_j)$ is equivalent to maximizing the projection of $\mb{p}$ onto $\dhat_j$.

We extend the idea of Euclidean distance profiles to the geodesic distances in simple polygons. Instead of computing the function from an arbitrary point $u$ to the $x$-axis, we compute it along the \emph{extended diameter} $\Gamma^*$-- the diameter of $P$ extended to the boundary of $\p$ -- introduced by de Berg and Theocharous~\cite{deberg-theocharous}. That is, the \emph{geodesic distance profile} of a point $u$ is a function $F_u: [0,L] \rightarrow \mathbb{R}$, where $L$ is the length of $\Gamma^*$, and $F_u(t)$ measures the geodesic distance from $u$ to a point on $\Gamma^*$ that is distance $t$ away from the left endpoint along $\Gamma^*$.

Consider the case when the shortest path from query $q$ to a farthest neighbor $p \in P$ intersects $\Gamma^*$. Choose an intersection point at distance $t_0$ from the left endpoint along $\Gamma^*$. Let $s_0\in[-1,1]$ be the slope of a supporting line to $F_p(t)$ at $t = t_0$.

We show that there is a function that has the form of a \emph{Euclidean} distance profile, is a lower bound for $F_p$, and is equal to $F_p(t)$ at $t=t_0$. We can therefore use the projection argument above to show that a similar process for selecting coreset points will produce an $\varepsilon$-coreset for $P$. We choose $O(\varepsilon^{-1/2})$ equally spaced angles $\theta_j$ in $[0,\pi]$. For each slope $s_j=-\cos\theta_j$, we add a point $p\in P$ of maximum $y$-intercept score from each side of $\Gamma^*$ containing input points. We also include the two diameter endpoints.

When $q$ and $p$ lie on opposite sides of $\Gamma^*$, we can choose $s_0$ so that $-s_0$ supports $F_q$ at $t_0$. Even though we don't know the query point $q$ ahead of time and, hence, cannot compute the geodesic distance profile $F_q(t)$ or determine $t_0$, one of the chosen slopes $s_j$ is a good enough approximation for $s_0$. Let $c_j \in C$ be the point selected at slope $s_j$ from the side containing $p$. Replacing $p$ by $c_j$ may change where the shortest path from $q$ meets $\Gamma^*$. We therefore use supporting lines of $F_{c_j}$ and $F_q$ with opposite slopes, so their sum gives the same lower bound at every crossing position.

In the case when the query $q$ and $p$ lie on the same side of $\Gamma^*$, their shortest path may still intersect $\Gamma^*$. We show that in this case one of the diameter endpoints is also a farthest neighbor of $q$. If neither endpoint is a farthest neighbor of $q$, the analysis of de Berg and Theocharous~\cite[Lemma~5]{deberg-theocharous} shows that the backward extension of $\pi(q,p)$ meets the original diameter at a point $q^*$ that has $p$ as a farthest neighbor. Since $\pi(q^*,p)$ passes through $q$, we can use the triangle inequality to transfer the bound from $q^*$ to $q$.

\section{Intuition in a Convex Polygon} \label{sec:convex}

We first consider a convex polygon $\mathcal P$, where geodesics are straight segments and distances are Euclidean. The convex hull of $P$ lies inside $\mathcal P$. If $P$ consists of a single point, then $C = P$. Otherwise, choose two input points at maximum distance, extend their segment to the polygon boundary, and place this extended diameter on the horizontal axis with its first endpoint at the origin $O$.

Following~\cite[Section~4]{agarwal-matousek-suri1992}, we construct the coreset by sampling $N=2\lceil\pi/\sqrt{2\varepsilon}\rceil$ equally spaced angles in $[0,2\pi)$ and selecting an input point of maximum signed projection in each sampled direction. Let $\Delta=2\pi/N\leq\sqrt{2\varepsilon}$. For $j=0,\ldots,N-1$, the angle $\phi_j=j\Delta$, measured counterclockwise from the positive horizontal axis, defines the unit vector $\dhat_j=(\cos\phi_j,\sin\phi_j)$. Choose $c_j\in P$ maximizing $\dhat_j\cdot\mb{p}$ over $p\in P$, breaking ties arbitrarily. The points $c_j$ lie on the boundary of the convex hull and form the coreset $C$.

Fix a query $q\in\mathcal P$ and let $p\in P$ be a farthest neighbor of $q$. Choose $j$ minimizing the angle between $\ve{qp}$ and $\dhat_j$. Denote this angle by $\delta$, so $\delta\leq\Delta/2$. Measuring projections from $q$ subtracts $\dhat_j\cdot\mb{q}$ from every projection in direction $\dhat_j$, so $c_j$ still maximizes the projection. Hence
\begin{align*}
\|\ve{qc_j}\|
&\geq \dhat_j\cdot\ve{qc_j}
 \geq \dhat_j\cdot\ve{qp}
 = \|\ve{qp}\|\cos\delta\\
&\geq (1-\delta^2/2)\|\ve{qp}\| \\
&\geq (1-\Delta^2/8)\|\ve{qp}\| \\
&\geq (1-\varepsilon)\|\ve{qp}\|
\end{align*}
Thus $C$ is an $\varepsilon$-coreset and $|C|\leq N=O(\varepsilon^{-1/2})$. 

We now express these projections using distance profiles along the diameter axis. Because the extended diameter lies on the horizontal axis, its points have coordinates $(t,0)$. Fix an input point $u=(a,b)$ above the axis, so $b>0$. The Euclidean distance from $(t,0)$ to $u$ defines the profile $F_u(t)=\sqrt{(t-a)^2+b^2}$ for all $t\in\mathbb R.$
Differentiation gives
\[
F'_u(t)=\frac{t-a}{F_u(t)},\qquad
F''_u(t)=\frac{b^2}{F_u(t)^3}>0
\]
Thus $F_u$ is convex, so its tangent at $t$ is a supporting line of slope $F'_u(t)\in(-1,1)$.

We define the $y$-intercept score of $u$ at slope $s\in[-1,1]$ by $\beta_u(s)=\inf_{t\in\mathbb{R}}(F_u(t)-st)$. For $-1<s<1$, this is the $y$-intercept of the supporting line of slope $s$. To relate this score to projections, fix a unit vector $\dhat=(\cos\phi,\sin\phi)$ with $0<\phi<\pi$. The projection of the vector from $(t,0)$ to $u$ in this direction is
\[
(a-t)\cos\phi+b\sin\phi
=-t\cos\phi+a\cos\phi+b\sin\phi
\]
This expression is at most $F_u(t)$, with equality at the position from which $u$ lies in the chosen direction. It therefore defines a supporting line of slope $-\cos\phi$, giving
\[
\beta_u(-\cos\phi)=a\cos\phi+b\sin\phi
=\dhat\cdot\mb{u}
\]
Thus, among input points above the axis, maximizing the $y$-intercept score at slope $-\cos\phi$ selects a point of maximum projection in direction $\dhat$. Reflection across the axis gives the corresponding identity for points below the axis and downward directions. For the horizontal directions $\phi=0$ and $\phi=\pi$, we simply select input points with the largest and smallest $x$-coordinates, respectively.

\begin{figure}[htbp]
\centering
\includegraphics[width=\linewidth]{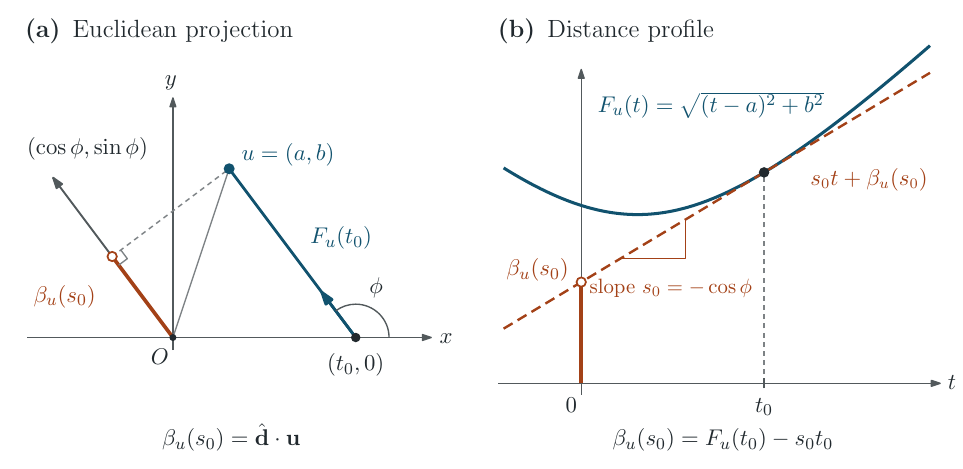}
\caption{The horizontal axis contains the extended diameter. (a) The signed projection of $\mb{u}$ in direction $\dhat=(\cos\phi,\sin\phi)$ equals $\beta_u(-\cos\phi)$ and is shown in red. Here $\dhat$ points from $(t_0,0)$ toward $u$. (b) At this coordinate $t_0$, the supporting slope is $s_0=-\cos\phi$ and the supporting line has height $F_u(t_0)$. Its $y$-intercept is the projection shown in (a).}
\label{fig:euclidean-intercept}
\end{figure}

Finally, we express the profile using its value and slope at one specified position. Fix a coordinate $t_0$ on the extended diameter and let $s_0=F'_u(t_0)$. The coordinate $t_0$ identifies the point $(t_0,0)$ where we measure these two quantities. The supporting line there has height $F_u(t_0)$ and $y$-intercept $\beta_u(s_0)=F_u(t_0)-s_0t_0$, as shown in Figure~\ref{fig:euclidean-intercept}.

The derivative formula gives $t_0-a=s_0F_u(t_0)$.
Writing $t-a=(t_0-a)+(t-t_0)$ and expanding the square, we obtain
\[
\begin{aligned}
F_u(t)^2 &= (t-a)^2+b^2 \\
&= F_u(t_0)^2+2(t_0-a)(t-t_0)+(t-t_0)^2 \\
&= F_u(t_0)^2+2s_0F_u(t_0)(t-t_0)+(t-t_0)^2
\end{aligned}
\]
Once $t_0$ is fixed, the value $F_u(t_0)$ and slope $s_0$ determine the entire Euclidean distance profile.

For an arbitrary simple polygon, we use the geodesic distance profile along the extended diameter and a supporting slope $s_0\in[-1,1]$ at $t_0$. Lemma~\ref{lem:quadratic-support} shows that the quadratic expression above is a lower bound for the squared geodesic profile. Its square root defines a Euclidean distance profile equal to the geodesic profile at $t_0$ and below it along the entire extended diameter. The projection estimate applies to this comparison profile, giving a nearby sampled line whose height at $t_0$ nearly recovers $F_u(t_0)$. Since this line lies below the geodesic profile, its intercept is at most the geodesic intercept score at the sampled slope. The height of the geodesic supporting line at $t_0$ is therefore at least that of the sampled line, so we obtain the same approximation guarantee as in the convex construction.

\section{Preliminaries}
\label{sec:geometry}
We now consider geodesic distances in an arbitrary simple polygon $\mathcal P$ and establish the geometric tools used in the coreset construction and its analysis.

The polygon $\mathcal P$, equipped with its geodesic distance, is a \emph{Hadamard space}, also referred to as a complete $\mathrm{CAT}(0)$ space~\cite[Theorem~A]{ricks} (Proof in Appendix). In such a space, distances between points on the sides of a geodesic triangle are at most the distances between corresponding points in a Euclidean triangle with the same side lengths. Every pair of points in $\mathcal P$ has a unique shortest path~\cite[Proposition~II.1.4]{bridson-haefliger}. When a geodesic is parameterized by arc length, the distance from a fixed point is a convex function of that parameter~\cite[Proposition~II.2.2]{bridson-haefliger}.

\subsection{The Extended Diameter}
We denote the boundary of $\mathcal P$ by $\partial\mathcal P$. For distinct $u,v\in\mathcal P$, we view $\pi(u,v)$ as directed from $u$ to $v$. Its \emph{backward extension} is the segment added by continuing its first segment in a straight line past $u$, until it first reaches $\partial\mathcal P$. Its \emph{forward extension} similarly continues its last segment past $v$. Let $\mathrm{diam}(P):=\max_{p_1,p_2\in P}\|\pi(p_1,p_2)\|$ denote the length of a geodesic diameter of $P$. If $\mathrm{diam}(P)=0$, then $P$ consists of a single point, which forms an exact coreset. When $\mathrm{diam}(P) > 0$, choose $p_1,p_2\in P$ such that $\|\pi(p_1,p_2)\|=\mathrm{diam}(P)$, and let $\Gamma:=\pi(p_1,p_2).$

The extended diameter $\Gamma^*$ consists of $\Gamma$ together with its backward and forward extensions. Let $\ell_1$ and $\ell_2$ denote the lengths of the extensions at $p_1$ and $p_2$, respectively. If an endpoint already lies on $\partial\mathcal{P}$, its extension has length zero.

Let $\gamma:[0,L]\to\mathcal P$ be the arc-length parameterization of $\Gamma^*$ in the orientation from $p_1$ to $p_2$, where $L:=\ell_1+\mathrm{diam}(P)+\ell_2$. The parameter $t$ measures length along $\Gamma^*$ from $\gamma(0)$. The boundary endpoints are $\gamma(0)$ and $\gamma(L)$, while $\gamma(\ell_1)=p_1$ and $\gamma(\ell_1+\mathrm{diam}(P))=p_2$.
\begin{figure}[htbp]
    \centering
    \includegraphics[width=\linewidth]{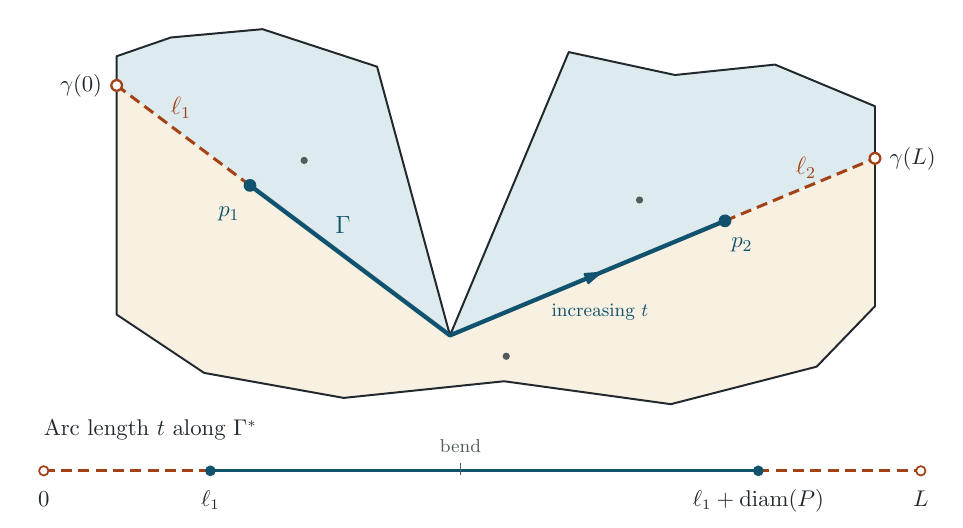}
        \caption{The extended diameter $\Gamma^*$. The solid path $\Gamma=\pi(p_1,p_2)$ has length $\mathrm{diam}(P)$, and the dashed extensions have lengths $\ell_1$ and $\ell_2$. The boundary endpoints are $\gamma(0)$ and $\gamma(L)$, where $L=\ell_1+\mathrm{diam}(P)+\ell_2$. The two blue regions lie on one side of $\Gamma^*$ and the beige region on the other. The lower diagram shows the corresponding arc-length parameter values.}
    \label{fig:extended-diameter}
\end{figure}
\begin{lemma}
\label{lem:extended-diameter-geodesic}
The extended diameter $\Gamma^*$ is the shortest path between its endpoints.
\end{lemma}

\begin{proof}
We first show that $\gamma$ is locally geodesic, meaning that for every $t\in[0,L]$, there exists $\rho>0$ such that the restriction of $\gamma$ to $[t-\rho,t+\rho]\cap[0,L]$ is a shortest path between its endpoints. Every subpath of $\Gamma$ is shortest between its endpoints because $\Gamma$ is a shortest path. Every subsegment of either extension is also shortest, since its length equals the Euclidean distance between its endpoints. At each endpoint of $\Gamma$ with a nonzero extension, the extension and the incident segment of $\Gamma$ lie on the same straight line and continue in the same direction. Thus a sufficiently small subpath crossing the junction is straight and therefore shortest. These observations establish that $\gamma$ is locally geodesic. Every local geodesic in a Hadamard space is a geodesic~\cite[Proposition~II.1.4(2)]{bridson-haefliger}. Thus $\gamma$ is a geodesic, and $\Gamma^*$ is a shortest path between its endpoints.
\end{proof}
Since every subpath of $\Gamma^*$ is shortest between its endpoints and $\gamma$ is parameterized by arc length, we have
\begin{equation}
\label{eq:gamma-distance}
\|\pi(\gamma(x),\gamma(y))\|=|x-y|
\qquad\text{for all }x,y\in[0,L]
\end{equation}
Equation~\eqref{eq:gamma-distance} gives the same relation between parameters and distances as on the horizontal axis in the convex construction. We now use $\gamma(t)$ in place of $(t,0)$ to define distance profiles.

\section{Distance Profiles and Supporting Lines}
\label{sec:profiles}

\subsection{Distance Profiles}
For a fixed point $u\in\mathcal{P}$, define its distance profile $F_u:[0,L]\to \mathbb{R}^+\cup\{0\}$ by $F_u(t):=\|\pi(u,\gamma(t))\|$. This function records the geodesic distance from $u$ to each position along the extended diameter.

\begin{lemma}
\label{lem:profile-lipschitz}
For every $u\in\mathcal{P}$, the distance profile $F_u$ is $1$-Lipschitz on $[0,L]$, meaning that $|F_u(x)-F_u(y)|\leq|x-y|$ for all $x,y\in[0,L]$.
\end{lemma}

\begin{proof}
Fix $u\in\mathcal{P}$ and $x,y\in[0,L]$. By the reverse triangle inequality and Equation~\eqref{eq:gamma-distance},
\[
|F_u(x)-F_u(y)|\leq\|\pi(\gamma(x),\gamma(y))\|=|x-y| \qedhere
\]
\end{proof}

\begin{lemma}[{\cite[Proposition~II.2.2]{bridson-haefliger}}]
\label{lem:profile-convexity}
For every $u\in\mathcal{P}$, the distance profile $F_u$ is convex on $[0,L]$.
\end{lemma}

\begin{lemma}[{\cite[Proposition~1.2(ii), Eq.~(2)]{sturm2002}}]
\label{lem:profile-squared-distance}
For every $u\in\mathcal{P}$, $x,y\in[0,L]$, and $\lambda\in[0,1]$,
\[
F_u((1-\lambda)x+\lambda y)^2
\leq (1-\lambda)F_u(x)^2+\lambda F_u(y)^2-\lambda(1-\lambda)(x-y)^2
\]
\end{lemma}

\subsection{Supporting Slopes and $y$-Intercept Scores}
In the convex construction, supporting lines gave lower bounds for the distance profiles. Geodesic distance profiles are convex but need not be differentiable, so we define supporting lines without using derivatives.

For $u\in\mathcal{P}$ and $t_0\in[0,L]$, a slope $s\in\mathbb{R}$ is a supporting slope of $F_u$ at $t_0$ if $F_u(t)\geq F_u(t_0)+s(t-t_0)$ for every $t\in[0,L]$. The function $t\mapsto F_u(t_0)+s(t-t_0)$ defines a supporting line of $F_u$ at $t_0$. This line passes through $(t_0,F_u(t_0))$ and lies on or below the graph of $F_u$ throughout $[0,L]$.

\begin{lemma}
\label{lem:bounded-supporting-slopes}
For every $u\in\mathcal{P}$ and $t_0\in[0,L]$, the distance profile $F_u$ has a supporting slope $s\in[-1,1]$ at $t_0$.
\end{lemma}

\begin{proof}
Fix $u\in\mathcal{P}$ and $t_0\in[0,L]$. First suppose $0<t_0<L$. By Lemma~\ref{lem:profile-convexity}, $F_u$ is convex and therefore has a supporting line at the point $t_0$. Let $s$ denote its slope. For every $t\in[0,L]$,
\begin{align*}
s(t-t_0)
&\leq F_u(t)-F_u(t_0) \tag*{(definition of supporting slope)}\\
&\leq |t-t_0| \tag*{(Lemma~\ref{lem:profile-lipschitz})}
\end{align*}
For $t>t_0$, we have $|t-t_0|=t-t_0$, so dividing by $t-t_0>0$ gives $s\leq1$. For $t<t_0$, we have $|t-t_0|=-(t-t_0)$, so dividing by $t-t_0<0$ gives $s\geq-1$. Thus $s\in[-1,1]$. If $t_0 = 0$, choose $s=-1$. If $t_0 = L$, choose $s=1$. For every $t\in[0,L]$,
\begin{align*}
F_u(t)&\geq F_u(0)-|t|=F_u(0)-t \tag*{(Lemma~\ref{lem:profile-lipschitz})}\\
F_u(t)&\geq F_u(L)-|t-L|=F_u(L)+(t-L) \tag*{(Lemma~\ref{lem:profile-lipschitz})}
\end{align*}
These are the supporting-line inequalities for the stated endpoint slopes
\end{proof}

We define $y$-intercept scores as in the convex construction, with the minimum now taken over $[0,L]$. For $u\in\mathcal{P}$ and $s\in[-1,1]$, let $\beta_u(s):=\min_{t\in[0,L]}\bigl(F_u(t)-st\bigr)$. This score is the largest $y$-intercept $b$ for which the line $y=st+b$ lies on or below the graph of $F_u$ throughout $[0,L]$. By Lemma~\ref{lem:profile-lipschitz}, $F_u$ is continuous, so the function $t\mapsto F_u(t)-st$ is continuous on the closed, bounded interval $[0,L]$ and therefore attains its minimum.

\begin{lemma}
\label{lem:intercept-support}
Let $u\in\mathcal{P}$, $t_0\in[0,L]$, and $s\in[-1,1]$. Then $s$ is a supporting slope of $F_u$ at $t_0$ if and only if $\beta_u(s)=F_u(t_0)-st_0$.
\end{lemma}

\begin{proof}
By definition, $s$ is a supporting slope of $F_u$ at $t_0$ if and only if $F_u(t)\geq F_u(t_0)+s(t-t_0)$ for every $t\in[0,L]$. Rearranging gives the equivalent condition
\[
F_u(t)-st\geq F_u(t_0)-st_0\qquad\text{for every }t\in[0,L]
\]
This holds if and only if $t_0$ minimizes $F_u(t)-st$ over $[0,L]$, i.e., $\beta_u(s)=F_u(t_0)-st_0$
\end{proof}

Recall from Section~2 that a Euclidean distance profile is determined by its value and slope at $t_0$. Substituting $F_u(t_0)$ and a supporting slope $s_0\in[-1,1]$ of $F_u$ at $t_0$ into the quadratic identity gives the auxiliary Euclidean distance profile
\[
  t\mapsto\sqrt{F_u(t_0)^2+2s_0F_u(t_0)(t-t_0)+(t-t_0)^2}.
\]
This profile agrees with $F_u$ at $t_0$ and, by the following lemma, lies on or below $F_u$ throughout $[0,L]$. We will use this lower profile to control the loss in the supporting line's height at $t_0$ when replacing $s_0$ by a sampled slope.

\begin{lemma}
\label{lem:quadratic-support}
Let $u\in\mathcal{P}$ and $t_0\in[0,L]$, and let $s_0\in[-1,1]$ be a supporting slope of $F_u$ at $t_0$. Then, for every $t\in[0,L]$, $F_u(t)^2\geq F_u(t_0)^2+2s_0F_u(t_0)(t-t_0)+(t-t_0)^2$
\end{lemma}

\begin{proof}
Fix $t\in[0,L]$ and $0<\lambda<1$, and set $t_\lambda:=(1-\lambda)t_0+\lambda t\in[0,L]$. Since $s_0$ is a supporting slope of $F_u$ at $t_0$, we have
\begin{align*}
F_u(t_\lambda)&\geq F_u(t_0)+s_0(t_\lambda-t_0) \tag*{(supporting slope)}\\
&=F_u(t_0)+\lambda s_0(t-t_0) \tag*{(definition of $t_\lambda$)}.
\end{align*}
Since $(F_u(t_\lambda)-F_u(t_0))^2\geq0$, expanding the square and rearranging gives
\begin{align*}
F_u(t_\lambda)^2 &\geq2F_u(t_0)F_u(t_\lambda)-F_u(t_0)^2 \\
&\geq2F_u(t_0)\bigl(F_u(t_0)+\lambda s_0(t-t_0)\bigr)-F_u(t_0)^2 \tag*{(supporting-line bound)}\\
&=F_u(t_0)^2+2\lambda s_0F_u(t_0)(t-t_0)
\end{align*}
Combining the lower bound above with Lemma~\ref{lem:profile-squared-distance} gives
\begin{align*}
F_u(t_0)^2+2\lambda s_0F_u(t_0)(t-t_0) \leq F_u(t_\lambda)^2
\leq(1-\lambda)F_u(t_0)^2&+\lambda F_u(t)^2-\lambda(1-\lambda)(t-t_0)^2\\
\lambda F_u(t_0)^2+2\lambda s_0F_u(t_0)(t-t_0)+\lambda(1-\lambda)(t-t_0)^2 &\leq\lambda F_u(t)^2 \\
F_u(t_0)^2+2s_0F_u(t_0)(t-t_0)+(1-\lambda)(t-t_0)^2 &\leq F_u(t)^2 \tag*{(dividing by $\lambda>0$)} \\
\intertext{Since the left-hand side is bounded above by $F_u(t)^2$ for every $0<\lambda<1$, the same bound holds in the limit as $\lambda\to0^+$. Thus,}
F_u(t_0)^2+2s_0F_u(t_0)(t-t_0)+(t-t_0)^2 &\leq F_u(t)^2
\end{align*} \qedhere
\end{proof}

\section{Coreset Definition and Analysis}
Let $N:=\lceil\pi/(2\sqrt{\varepsilon})\rceil$ and let $\theta_1,\theta_2,\ldots,\theta_N$ denote the midpoints of the $N$ equal subintervals of $[0,\pi]$, in increasing order. We define the angular spacing $\Delta:=\pi/N$. Note that $\Delta\leq2\sqrt{\varepsilon}$. Thus every angle $\theta\in[0,\pi]$ lies within $\Delta/2\leq\sqrt{\varepsilon}$ of a sampled angle. For each sampled angle $\theta_j$, we define the sampled slope $s_j:=-\cos\theta_j$.

If $\mathrm{diam}(P)=0$, then $P$ consists of a single point and we take $C=P$. Otherwise, denote the two side regions of $\Gamma^*$ by $\mathcal P_1(\Gamma^*)$ and $\mathcal P_2(\Gamma^*)$, excluding $\Gamma^*$ itself from both. The interior of either region may be disconnected. We select representative points from the input points in each of these regions and denote the representative sets by $C(\mathcal P_1(\Gamma^*))$ and $C(\mathcal P_2(\Gamma^*))$, respectively. A side containing no input points contributes no representatives. When $P\cap\mathcal P_1(\Gamma^*)$ is nonempty, we select its representatives as follows. 
\begin{enumerate}
   \item[--] For each sampled slope $s_j$, select a point $c_j\in P\cap\mathcal P_1(\Gamma^*)$ whose $y$-intercept score $\beta_{c_j}(s_j)$ is largest among all points $p\in P\cap\mathcal P_1(\Gamma^*)$, breaking ties arbitrarily. Add $c_j$ to $C(\mathcal P_1(\Gamma^*))$.
\end{enumerate}
The representatives on the other side are selected in the same way. Together with the diameter endpoints, these sets form the coreset $C=\{p_1,p_2\}\cup C(\mathcal P_1(\Gamma^*))\cup C(\mathcal P_2(\Gamma^*))$. 

\begin{lemma}
\label{lem:sampled-slope-bound}
Let $u\in\mathcal{P}$, $t_0\in[0,L]$, $\beta_u(s_j) = \min_{0 \leq t \leq L}(F_u(t) - s_j t)$ and suppose $s_0 = -\cos\theta$ is a supporting slope of the geodesic distance profile $F_u$ at $t_0$, where $\theta\in[0,\pi]$. Let $\theta_j$ be a sampled angle such that $|\theta-\theta_j|\leq\Delta/2$. Then,
\[
\beta_u(s_j)+s_jt_0\geq\left(1-\frac{\varepsilon}{2}\right)F_u(t_0).
\]
\end{lemma}

\begin{proof}
Fix $t\in[0,L]$. Substituting $s_0=-\cos\theta$ into the bound in Lemma~7, we obtain
\begin{align*}
F_u(t)^2 &\geq F_u(t_0)^2-2F_u(t_0)(t-t_0)\cos\theta+(t-t_0)^2\\
&=(t_0-t)^2+2(t_0-t)F_u(t_0)\cos\theta +F_u(t_0)^2\cos^2\theta+F_u(t_0)^2\sin^2\theta\\
&=\bigl(t_0-t+F_u(t_0)\cos\theta\bigr)^2 +F_u(t_0)^2\sin^2\theta
\end{align*}
The square root of the right-hand side is the Euclidean distance profile determined by $F_u(t_0)$ and the supporting slope $-\cos\theta$. Since $F_u(t)\geq0$, the Euclidean distance profile is the lower bound for the geodesic distance profile for $0 \leq t \leq L$ and equality holds when $t = t_0$. Applying the Euclidean projection bound (Cauchy--Schwarz) and using $\cos^2\theta_j+\sin^2\theta_j=1$ gives
\begin{align}
F_u(t)-s_jt
&\geq\sqrt{\bigl(t_0-t+F_u(t_0)\cos\theta\bigr)^2 +F_u(t_0)^2\sin^2\theta}-s_jt \notag\\
&\geq\bigl(t_0-t+F_u(t_0)\cos\theta\bigr)\cos\theta_j \notag\\
&\qquad{}+F_u(t_0)\sin\theta\sin\theta_j-s_jt \tag*{($\sqrt{a^2+b^2}\geq a\cos x+b\sin x$)}\\
&=F_u(t_0)\bigl(\cos\theta\cos\theta_j
+\sin\theta\sin\theta_j\bigr)-s_jt_0 \tag*{($s_j=-\cos\theta_j$)}\\
&=F_u(t_0)\cos(\theta-\theta_j)-s_jt_0 \qquad\text{($\cos(x-y)=\cos x\cos y+\sin x\sin y$)}
\label{eq:sampled-slope-pointwise}
\end{align}
This holds for every $t\in[0,L]$, and the right-hand side does not depend on $t$. Therefore,
\begin{align*}
\beta_u(s_j)+s_jt_0
&=\min_{t\in[0,L]}\bigl(F_u(t)-s_jt\bigr)+s_jt_0 \tag*{(definition of $\beta_u$)}\\
&\geq F_u(t_0)\cos(\theta-\theta_j) \tag*{Equation~\eqref{eq:sampled-slope-pointwise}}\\
&\geq F_u(t_0)\left(1-\frac{(\theta-\theta_j)^2}{2}\right) \tag*{($\cos x\geq1-x^2/2$)}\\
&\geq F_u(t_0)\left(1-\frac{\Delta^2}{8}\right) \tag*{($|\theta-\theta_j|\leq\Delta/2$)}\\
&\geq\left(1-\frac{\varepsilon}{2}\right)F_u(t_0) \qedhere
\end{align*}
\end{proof}
\begin{figure}[htbp]
    \centering
    \includegraphics[width=\linewidth]{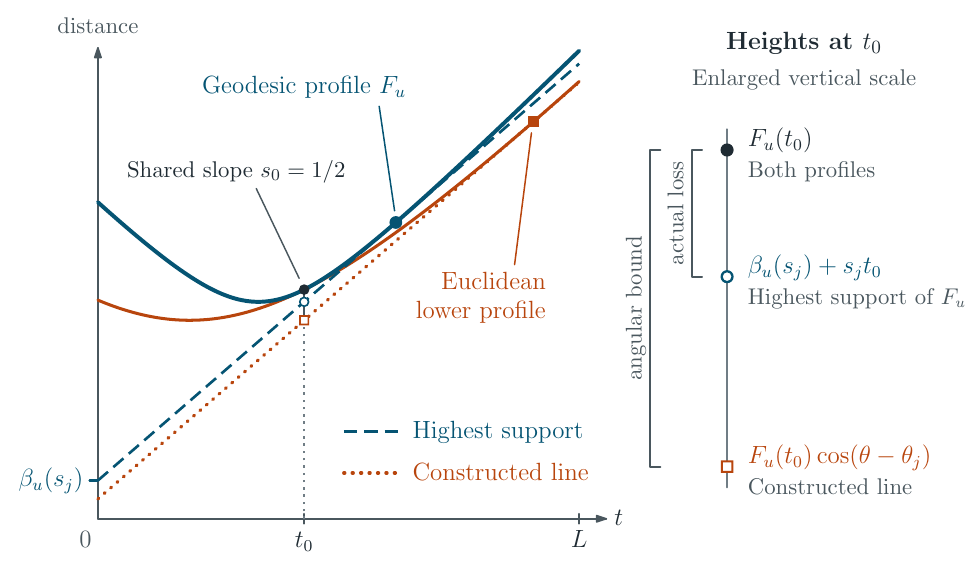}
       \caption{The sampled-slope bound. In this example, the geodesic profile $F_u$ and its Euclidean lower profile meet at $t_0$ with slope $s_0=\frac{1}{2}$. The dashed blue and dotted orange lines have sampled slope $s_j=-\cos\theta_j=\sqrt{3}/2$. The blue line is the highest supporting line of $F_u$ with that slope. The orange line is obtained by applying the projection bound to the Euclidean lower profile. At $t_0$, their heights satisfy $F_u(t_0)\geq\beta_u(s_j)+s_jt_0 \geq F_u(t_0)\cos(\theta-\theta_j)$.}
    \label{fig:sampled-slope-bound}
\end{figure}
The preceding lemma approximates $F_u(t_0)$, the distance from $\gamma(t_0)$ on the extended diameter to $u$. We now use these profile bounds to prove the approximation guarantee for queries throughout $\mathcal P$. Our case analysis uses the following result of de Berg and Theocharous.

\begin{lemma}[{\cite[Lemma~5 and Observation~4]{deberg-theocharous}}]
\label{lem:diameter-query-reduction}
Every query point $q\in\mathcal{P}$ has a farthest neighbor $p\in P$ such that either $\pi(q,p)$ intersects $\Gamma^*$, or the backward extension of $\pi(q,p)$ meets $\Gamma$ at a point $q^*$ such that $p$ is also a farthest neighbor of $q^*$.
\end{lemma}

Pick an arbitrary query point $q\in\mathcal{P}$ and let $p\in P$ be a farthest neighbor of $q$. We show that there exists a point $c\in C$ such that
\[
\|\pi(q,c)\|\geq(1-\varepsilon)\|\pi(q,p)\|
\]

First we consider the case when $q$ and $p$ lie on the same side of $\Gamma^*$.
\begin{lemma}[Same-Side Query]
\label{lem:same-side-approximation}
Let $q\in\mathcal{P}$ and let $p\in P$ be a farthest neighbor of $q$. Suppose $q$ and $p$ lie on the same side of $\Gamma^*$. Then there exists $c\in C$ such that $\|\pi(q,c)\|\geq(1-\varepsilon)\|\pi(q,p)\|.$
\end{lemma}

\begin{proof}
Without loss of generality, suppose $q,p\in\mathcal{P}_1(\Gamma^*)$. We distinguish two cases.

\paragraph*{Case 1: $\pi(q,p)\cap\Gamma^*\neq\emptyset$.}
We show that one of the diameter endpoints is also a farthest neighbor of $q$. Extend $\pi(q,p)$ in both directions until it reaches $\partial\mathcal{P}$, and let $\bar q$ and $\bar p$ be the resulting boundary endpoints, respectively. An extension has length zero if its endpoint already lies on $\partial\mathcal{P}$. As in the proof of Lemma~\ref{lem:extended-diameter-geodesic}, the extended path is locally geodesic and hence is the shortest path $\pi(\bar q,\bar p)$.

Suppose the backward extension of $\pi(q,p)$ intersects $\Gamma^*$ at a point $v$. Let $u\in\pi(q,p)\cap\Gamma^*$. Since $u,v\in\Gamma^*$, uniqueness of shortest paths implies that $\pi(v,u)$ is contained in $\Gamma^*$. However, $q$ lies on $\pi(v,u)$, contradicting the assumption that $q\notin\Gamma^*$. By a symmetric argument, the forward extension cannot intersect $\Gamma^*$ either.

Since neither extension intersects $\Gamma^*$, the points $\bar q$ and $\bar p$ lie on the same side of $\Gamma^*$ as $q$ and $p$. Without loss of generality, the four points occur in the order $\gamma(0),\bar p,\bar q,\gamma(L)$ along $\partial\mathcal{P}$, as shown in Figure~\ref{fig:same-side-case-1}(a).

\begin{figure}[htbp]
    \centering
    \includegraphics[width=\linewidth]{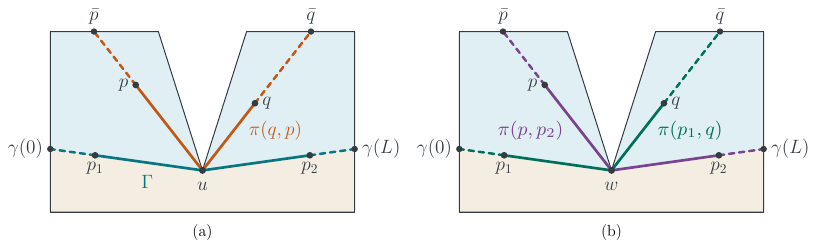}
    \caption{(a) The path $\pi(q,p)$ intersects $\Gamma^*$ at $u$. (b) The green and purple paths use the same four dashed extensions and intersect at $w$. In this example, $u=w$.}
    \label{fig:same-side-case-1}
\end{figure}

We now adapt the argument of de Berg and Theocharous~\cite[Lemma~5, Case~II]{deberg-theocharous}. Using the four extensions in Figure~\ref{fig:same-side-case-1}(a), we construct the two paths
\begin{align*}
\gamma(0)&\longrightarrow p_1\xrightarrow{\pi(p_1,q)}q\longrightarrow\bar q,\\
\bar p&\longrightarrow p\xrightarrow{\pi(p,p_2)}p_2\longrightarrow\gamma(L).
\end{align*}
Since their endpoints alternate along $\partial\mathcal{P}$, these two paths must intersect at some point $w$, as shown in Figure~\ref{fig:same-side-case-1}(b).

Following the first path from $\gamma(0)$ to $w$ and the second path from $w$ to $\gamma(L)$ yields a path of length at least $L$, since $\Gamma^*$ is shortest between these endpoints. Similarly, following the second path from $\bar p$ to $w$ and the first path from $w$ to $\bar q$ yields a path of length at least $\|\pi(\bar q,\bar p)\|$. Splitting the two paths at $w$ and reconnecting their portions leaves their combined length unchanged.

Let $E$ denote the sum of the lengths of the four extensions. We obtain
\begin{align*}
\|\pi(q,p)\|+\mathrm{diam}(P)+E
&=\|\pi(\bar q,\bar p)\|+L \tag*{(definitions of $E$ and $L$)}\\
&\leq\|\pi(q,p_1)\|+\|\pi(p,p_2)\|+E \tag*{(recombining the paths at $w$)}\\
&\leq\|\pi(q,p_1)\|+\mathrm{diam}(P)+E \tag*{($p,p_2\in P$)}.
\end{align*}
Subtracting $\mathrm{diam}(P)+E$ from both sides gives
\[
\|\pi(q,p)\|\leq\|\pi(q,p_1)\|.
\]
Since $p$ is a farthest neighbor of $q$, equality holds. Thus $p_1$ is also a farthest neighbor of $q$. If the diameter endpoints were exchanged, the same argument establishes that $p_2$ is a farthest neighbor of $q$. Since $p_1,p_2\in C$, the coreset contains an exact answer.

\paragraph*{Case 2: $\pi(q,p)\cap\Gamma^*=\emptyset$.}
If either diameter endpoint is a farthest neighbor of $q$, then $C$ contains an exact answer because $p_1,p_2\in C$.

Otherwise, the same-side case analysis in the proof of de Berg and Theocharous's Lemma~5 rules out all cases except the one in which the backward extension of $\pi(q,p)$ meets $\Gamma$ at a point $q^*$~\cite[Lemma~5]{deberg-theocharous}. Figure~\ref{fig:same-side-query} shows this configuration. Since $q^*$ lies on the backward extension of $\pi(q,p)$, the extended path from $q^*$ through $q$ to $p$ is shortest. Hence,
\begin{equation}
\label{eq:same-side-additivity}
\|\pi(q^*,p)\|=\|\pi(q^*,q)\|+\|\pi(q,p)\|
\end{equation}

\begin{figure}[htbp]
    \centering
    \includegraphics[width=0.6\linewidth]{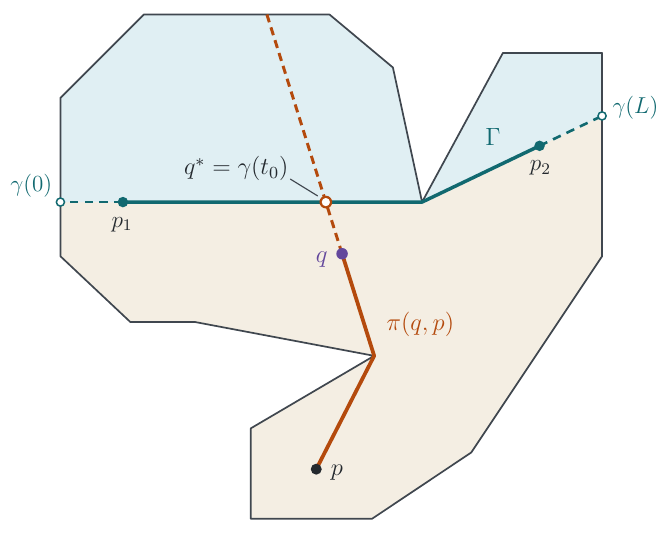}
    \caption{The same-side case with $p$ a farthest neighbor of $q$. The backward extension of $\pi(q,p)$, shown dashed in orange, meets $\Gamma$ at $q^*=\gamma(t_0)$.}
    \label{fig:same-side-query}
\end{figure}

At $q^*$, maximizing the $y$-intercept score plays the same role as maximizing the projection in the convex construction. The sampled-slope bound gives an approximation to $\|\pi(q^*,p)\|$ using a selected representative.

To apply the profile bounds at $q^*$, let $t_0\in[\ell_1,\ell_1+\mathrm{diam}(P)]$ satisfy $\gamma(t_0)=q^*$. By Lemma~\ref{lem:bounded-supporting-slopes}, $F_p$ has a supporting slope $-\cos\theta$ at $t_0$ for some $\theta\in[0,\pi]$. Let $\theta_j$ be a sampled angle such that $|\theta-\theta_j|\leq\Delta/2$, and let $c_j$ be the coreset point selected at slope $s_j$ from $\mathcal{P}_1(\Gamma^*)$. Since $p$ is among the candidates for this representative,
\begin{align*}
F_{c_j}(t_0) &\geq\beta_{c_j}(s_j)+s_jt_0 \tag*{(definition of $\beta_{c_j}$)}\\
&\geq\beta_p(s_j)+s_jt_0 \tag*{(choice of $c_j$)}\\
&\geq\left(1-\frac{\varepsilon}{2}\right)F_p(t_0) \tag*{(Lemma~\ref{lem:sampled-slope-bound})}
\end{align*}
To transfer this bound back to $q$, we first bound $F_p(t_0)$ in terms of $\|\pi(q,p)\|$. Since $q^*\in\Gamma$, convexity of $F_p$ gives
\begin{align*}
F_p(t_0) &\leq\max\{\|\pi(p,p_1)\|,\|\pi(p,p_2)\|\} \tag*{(Lemma~\ref{lem:profile-convexity})}\\
&\leq\mathrm{diam}(P) \leq\|\pi(p_1,q)\|+\|\pi(q,p_2)\| \tag*{(triangle inequality)}\\
&\leq2\|\pi(q,p)\| \tag*{($p$ is a farthest neighbor of $q$)}
\end{align*}
We therefore obtain
\begin{align*}
\|\pi(q,c_j)\|
&\geq F_{c_j}(t_0)-\|\pi(q^*,q)\| \tag*{(triangle inequality)}\\
&\geq\left(1-\frac{\varepsilon}{2}\right)F_p(t_0)-\|\pi(q^*,q)\|\\
&=\|\pi(q,p)\|-\frac{\varepsilon}{2}F_p(t_0) \tag*{(Equation~\eqref{eq:same-side-additivity})}\\
&\geq(1-\varepsilon)\|\pi(q,p)\| \tag*{(bound on $F_p(t_0)$)}
\end{align*}
Since $c_j\in C$, this proves the claim.
\end{proof}

Now let us consider opposite-side queries. Without loss of generality, suppose $q\in\mathcal{P}_2(\Gamma^*)$ and $p\in\mathcal{P}_1(\Gamma^*)$. Replacing $p$ by a representative on its side may change where the shortest path from $q$ meets $\Gamma^*$. We therefore combine supporting lines of $F_p$ and $F_q$ with opposite slopes to obtain a lower bound that holds for every crossing position.

For two Euclidean points on opposite sides of the horizontal axis, the distance between them is the minimum sum of their distances to a common point on the axis. The minimum is attained where their joining segment crosses the axis. The following lemma gives the corresponding description using geodesic distances and the extended diameter.

\begin{lemma}
\label{lem:profile-sum-minimum}
Let $q\in\mathcal{P}$ and $p\in P$ lie on opposite sides of $\Gamma^*$. Then, $\|\pi(q,p)\|=\min_{t\in[0,L]}\bigl(F_q(t)+F_p(t)\bigr).$ Every $t_0\in[0,L]$ with $\gamma(t_0)\in\pi(q,p)$ attains this minimum.
\end{lemma}

\begin{figure}[htbp]
    \centering
    \includegraphics[width=0.6\linewidth]{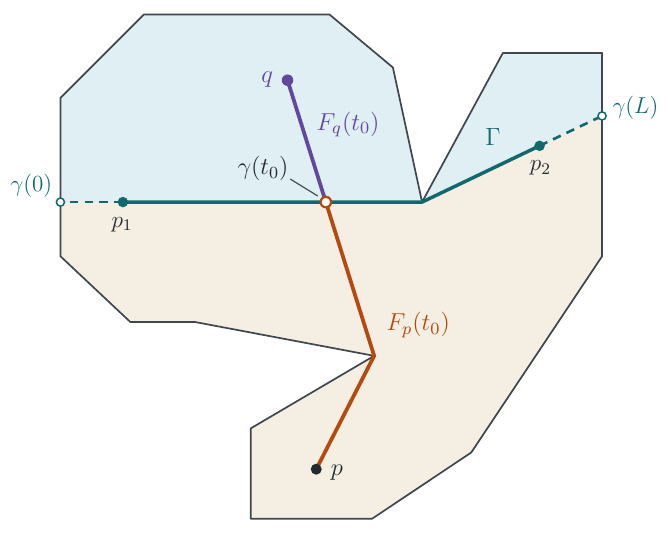}
    \caption{The crossing case with $p$ a farthest neighbor of $q$. The shortest path $\pi(q,p)$ crosses $\Gamma^*$ at $\gamma(t_0)$. The purple and orange portions have lengths $F_q(t_0)$ and $F_p(t_0)$, respectively, so $F_q(t_0)+F_p(t_0)=\|\pi(q,p)\|$.}
    \label{fig:crossing-query}
\end{figure}

\begin{proof}
Since $q$ and $p$ lie on opposite sides of $\Gamma^*$, their shortest path intersects $\Gamma^*$. Let $t_0\in[0,L]$ be a parameter such that $\gamma(t_0)\in\pi(q,p)$. Figure~\ref{fig:crossing-query} shows this configuration. Thus, for every $t\in[0,L]$,
\begin{align*}
F_q(t)+F_p(t) &=\|\pi(q,\gamma(t))\|+\|\pi(\gamma(t),p)\| \tag*{(definitions of $F_q$ and $F_p$)}\\
&\geq\|\pi(q,p)\| \tag*{(triangle inequality)}\\
&=\|\pi(q,\gamma(t_0))\|+\|\pi(\gamma(t_0),p)\| \tag*{(splitting $\pi(q,p)$)}\\
&=F_q(t_0)+F_p(t_0) \tag*{(definitions of $F_q$ and $F_p$)}
\end{align*}
Hence $t_0$ attains the minimum, whose value is $\|\pi(q,p)\|$.
\end{proof}

If the sum of two differentiable Euclidean distance profiles attains its minimum at $t_0$ with $0<t_0<L$, their supporting slopes at $t_0$ add to zero. The following lemma gives the corresponding statement for supporting slopes of the geodesic profiles. Opposite slopes cancel the linear terms when the supporting lines are added, making their sum independent of the crossing position. 
\begin{lemma}
\label{lem:opposite-supporting-slopes}
Let $q\in\mathcal{P}$ and $p\in P$, and suppose $t_0\in[0,L]$ minimizes $F_p(t)+F_q(t)$. Then there exists $s\in[-1,1]$ such that $s$ is a supporting slope of $F_p$ at $t_0$ and $-s$ is a supporting slope of $F_q$ at $t_0$.
\end{lemma}

\begin{proof}
For each $u\in\{p,q\}$, let $F'_{u,-}$ and $F'_{u,+}$ be the left and right derivatives, respectively. Convexity gives the one-sided derivatives used below, and the $1$-Lipschitz property bounds them in $[-1,1]$. First suppose $0<t_0<L$. By convexity, the supporting slopes of $F_p$ and $F_q$ fill the intervals
$\left[F'_{p,-}(t_0),F'_{p,+}(t_0)\right]
\text{and}
\left[F'_{q,-}(t_0),F'_{q,+}(t_0)\right],$
respectively. We seek one slope from each interval whose sum is zero. The smallest possible sum is obtained by choosing both left derivatives, and the largest by choosing both right derivatives. Since every intermediate slope is allowed for each profile, the possible sums fill the entire interval
\[
\left[
F'_{p,-}(t_0)+F'_{q,-}(t_0),\;
F'_{p,+}(t_0)+F'_{q,+}(t_0)
\right].
\]
Since $F_p(t)+F_q(t)$ is minimized at $t = t_0$,
\begin{align*}
F'_{p,-}(t_0)+F'_{q,-}(t_0) &\leq0, \quad F'_{p,+}(t_0)+F'_{q,+}(t_0) \geq0
\end{align*}
Thus the smallest possible sum is nonpositive and the largest is nonnegative. Because every value between them is attainable, we can choose a pair of supporting slopes whose sum is zero. Denote the slope chosen for $F_p$ by $s$. The slope chosen for $F_q$ must then be $-s$. Both belong to $[-1,1]$, since the left and right derivatives bounding their intervals belong to $[-1,1]$.

Now suppose $t_0=0$. At this endpoint, moving to the right cannot decrease the sum, but may increase it. Therefore,
\[
F'_{p,+}(0)+F'_{q,+}(0) \geq0
\]
Choose $s:=F'_{p,+}(0)$, which supports $F_p$ at $0$ by convexity. Rearranging the preceding inequality gives
\[
-s\leq F'_{q,+}(0)
\]
By convexity, the line through $(0,F_q(0))$ with slope $F'_{q,+}(0)$ supports $F_q$ at $0$. Replacing its slope by $-s$, while keeping its value at $0$ fixed, can only lower the line for $t\geq0$. Thus, for every $t\in[0,L]$,
\begin{align*}
F_q(0)-st &\leq F_q(0)+F'_{q,+}(0)t \tag*{(since $-s\leq F'_{q,+}(0)$ and $t\geq0$)}\\
&\leq F_q(t) \tag*{(convexity)}
\end{align*}
Equality holds at $t=0$, so $-s$ is a supporting slope of $F_q$ at $0$. Since $s\in[-1,1]$, $-s$ also belongs to $[-1,1]$. Replacing $t$ by $L-t$ reduces the case $t_0=L$ to the case $t_0=0$.

\end{proof}
Lemma~\ref{lem:profile-sum-minimum} expresses the distance between $q$ and $p$ on opposite sides of $\Gamma^*$ as a minimum over crossing positions. We can also express this distance as a maximum over slopes.
\[
\|\pi(q,p)\|=\min_{t\in[0,L]}\bigl(F_q(t)+F_p(t)\bigr)
=\max_{s\in[-1,1]}\bigl(\beta_q(-s)+\beta_p(s)\bigr)
\]
Let $t_0$ be a parameter that attains the minimum. For every $s\in[-1,1]$, the definition of the $y$-intercept score gives
\[
\beta_q(-s)+\beta_p(s)
\leq\bigl(F_q(t_0)+st_0\bigr)+\bigl(F_p(t_0)-st_0\bigr)
=\|\pi(q,p)\|
\]
By Lemma~\ref{lem:opposite-supporting-slopes}, we can choose $s$ so that $s$ supports $F_p$ at $t_0$ and $-s$ supports $F_q$ there. For this choice of $s$, equality holds by Lemma~\ref{lem:intercept-support}.

For each sampled slope $s_j$, the term $\beta_q(-s_j)$ is the same for all input points $p$. Thus, on each side of $\Gamma^*$, we can select a point maximizing $\beta_q(-s_j)+\beta_p(s_j)$ simply by maximizing $\beta_p(s_j)$, without knowing $q$.

\begin{lemma}
\label{lem:opposite-side-approximation}
Let $q\in\mathcal{P}$ and let $p\in P$ be a farthest neighbor of $q$. Suppose $q$ and $p$ lie on opposite sides of $\Gamma^*$. Then there exists $c\in C$ such that
\[
\|\pi(q,c)\|\geq(1-\varepsilon)\|\pi(q,p)\|.
\]
\end{lemma}

\begin{proof}
Let $t_0\in[0,L]$ be a parameter that minimizes $F_p(t)+F_q(t)$, as in Lemma~\ref{lem:profile-sum-minimum}. By Lemma~\ref{lem:opposite-supporting-slopes}, there exists $\theta\in[0,\pi]$ such that $-\cos\theta$ supports $F_p$ at $t_0$ and $-\cos(\pi-\theta)=\cos\theta$ supports $F_q$ there.

Let $\theta_j$ be a sampled angle such that $|\theta-\theta_j|\leq\Delta/2$, and let $c_j$ be the representative selected at slope $s_j$ from $\mathcal{P}_1(\Gamma^*)$. For the fixed query $q$, the definition of the $y$-intercept score gives $F_q(t)\geq\beta_q(-s_j)-s_jt$ for every $t\in[0,L]$. We use the slope $-s_j$ so that its linear term cancels the $s_jt$ term in the bound for $F_{c_j}$. The chosen supporting slope of $F_q$ at $t_0$ is $-\cos(\pi-\theta)$, and $-s_j=-\cos(\pi-\theta_j)$. Since $|(\pi-\theta)-(\pi-\theta_j)|=|\theta-\theta_j|\leq\Delta/2$, Lemma~\ref{lem:sampled-slope-bound} also applies to the bound for $F_q$ at $t_0$.

Since $q$ and $c_j$ lie on opposite sides of $\Gamma^*$, we obtain
\begin{align*}
\|\pi(q,c_j)\|
&=\min_{t\in[0,L]}\bigl(F_q(t)+F_{c_j}(t)\bigr) \tag*{(Lemma~\ref{lem:profile-sum-minimum})}\\
&\geq\min_{t\in[0,L]}\bigl(\beta_q(-s_j)-s_jt+\beta_{c_j}(s_j)+s_jt\bigr) \tag*{($y$-intercept scores)}\\
&=\beta_q(-s_j)+\beta_{c_j}(s_j) \\
&\geq\beta_q(-s_j)+\beta_p(s_j) \tag*{(choice of $c_j$)}\\
&=\bigl(\beta_q(-s_j)-s_jt_0\bigr)+\bigl(\beta_p(s_j)+s_jt_0\bigr)\\
&\geq\left(1-\frac{\varepsilon}{2}\right)\bigl(F_q(t_0)+F_p(t_0)\bigr) \tag*{(Lemma~\ref{lem:sampled-slope-bound})}\\
&=\left(1-\frac{\varepsilon}{2}\right)\|\pi(q,p)\| \geq(1-\varepsilon)\|\pi(q,p)\| \tag*{(Lemma~\ref{lem:profile-sum-minimum})}
\end{align*}
Since $c_j\in C$, this proves the claim.
\end{proof}

\begin{theorem}
\label{thm:coreset-guarantee}
Let $\mathcal{P}$ be a simple polygon, and let $P$ be a finite, nonempty set of points in $\mathcal{P}$. For every $0<\varepsilon<1$, there exists an $\varepsilon$-coreset $C\subseteq P$ of size $O(\varepsilon^{-1/2})$ such that
\[
\max_{c\in C}\|\pi(q,c)\|
\geq(1-\varepsilon)\max_{p\in P}\|\pi(q,p)\|
\qquad\text{for every }q\in\mathcal{P}.
\]
\end{theorem}

\begin{proof}
If $\mathrm{diam}(P)=0$, then $C=P$ consists of a single point and gives an exact answer to every query. Hence assume $\mathrm{diam}(P)>0$. Fix $q\in\mathcal{P}$ and let $p\in P$ be a farthest neighbor of $q$. We distinguish four cases.

\paragraph*{Case 1: $p\in\Gamma^*$.}
An input point cannot lie on either extension beyond $\Gamma$, since its distance to the opposite diameter endpoint would exceed $\mathrm{diam}(P)$ by Equation~\eqref{eq:gamma-distance}. Thus $p\in\Gamma$. Convexity of $F_q$ gives
\begin{align*}
\|\pi(q,p)\| &\leq\max\{\|\pi(q,p_1)\|,\|\pi(q,p_2)\|\} \tag*{(Lemma~\ref{lem:profile-convexity})}\\
&\leq\max_{c\in C}\|\pi(q,c)\| \tag*{($p_1,p_2\in C$)}
\end{align*}
Therefore $C$ contains an exact answer.

\paragraph*{Case 2: $p\notin\Gamma^*$ and $q\in\Gamma^*$.}
Let $t_0\in[0,L]$ satisfy $\gamma(t_0)=q$. By Lemma~\ref{lem:bounded-supporting-slopes}, choose a supporting slope $-\cos\theta$ of $F_p$ at $t_0$, with $\theta\in[0,\pi]$. Let $\theta_j$ be a sampled angle such that $|\theta-\theta_j|\leq\Delta/2$, and let $c_j$ be the representative selected at slope $s_j = -\cos(\theta_j)$ from the side containing $p$. Then,
\begin{align*}
\|\pi(q,c_j)\|
&=F_{c_j}(t_0) \tag*{(definition of $F_{c_j}$)}\\
&\geq\beta_{c_j}(s_j)+s_jt_0 \tag*{(definition of $\beta_{c_j}$)}\\
&\geq\beta_p(s_j)+s_jt_0 \tag*{(choice of $c_j$)}\\
&\geq\left(1-\frac{\varepsilon}{2}\right)F_p(t_0) \tag*{(Lemma~\ref{lem:sampled-slope-bound})}\\
&=\left(1-\frac{\varepsilon}{2}\right)\|\pi(q,p)\| \geq(1-\varepsilon)\|\pi(q,p)\| \tag*{(definition of $F_p$)}
\end{align*}

\paragraph*{Case 3: $q$ and $p$ lie off $\Gamma^*$ on the same side.}
By Lemma~\ref{lem:same-side-approximation}, there exists $c\in C$ such that $\|\pi(q,c)\|\geq(1-\varepsilon)\|\pi(q,p)\|$.

\paragraph*{Case 4: $q$ and $p$ lie off $\Gamma^*$ on opposite sides.}
By Lemma~\ref{lem:opposite-side-approximation}, there exists $c\in C$ such that $\|\pi(q,c)\|\geq(1-\varepsilon)\|\pi(q,p)\|$.

\par\medskip
These cases establish the approximation guarantee for every query $q\in\mathcal{P}$. To bound the size of $C$, each side contributes at most one representative for each of the $N$ sampled slopes, with an empty side contributing none. Including the diameter endpoints, we obtain
\[
|C|\leq2N+2
=2\left\lceil\frac{\pi}{2\sqrt{\varepsilon}}\right\rceil+2
=O(\varepsilon^{-1/2}) \qedhere
\]
\end{proof}

\section{Lower Bound on the Coreset Size}
\label{sec:lower-bound}
We construct an instance for which every input point must be retained to satisfy the approximation guarantee. Let $\mathcal{P}:=[-1,1]\times[-1,1]$. Fix $0<\varepsilon\leq1/4$, set $n:=\lfloor1/\sqrt{\varepsilon}\rfloor\geq2$, and let $P$ consist of $n$ equally spaced points on the unit circle centered at the origin. Since $\mathcal{P}$ is a square and therefore convex, all distances in this construction are Euclidean.
\begin{figure}[htbp]
    \centering
    \includegraphics[pagebox=artbox,width=0.48\linewidth]{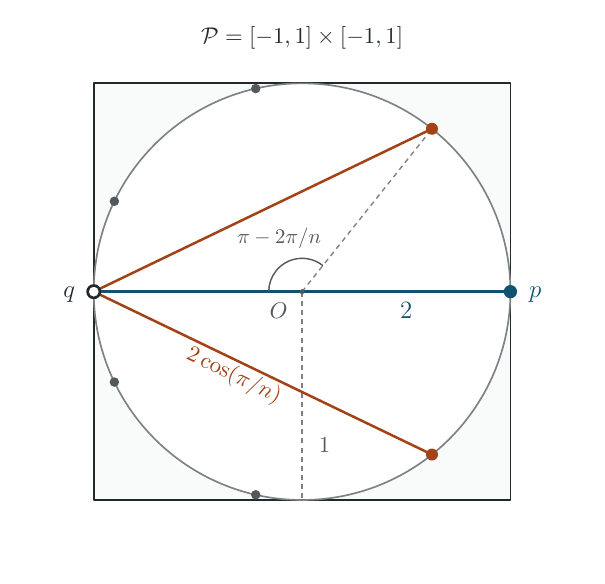}
    \caption{The lower-bound construction, illustrated with $n=7$. The filled points form $P$, and the query $q$ is diametrically opposite $p$ on the unit circle. The blue segment from $q$ to $p$ has length $2$. The orange segments join $q$ to the two neighbors of $p$ and each has length $2\cos(\pi/n)$.}
    \label{fig:lower-bound}
\end{figure}
\begin{lemma}
\label{lem:coreset-size-lower-bound}
For the set $P$ constructed above, every $\varepsilon$-coreset $C\subseteq P$ satisfies $C=P$.
\end{lemma}

\begin{proof}
Suppose $C$ omits some $p\in P$, and let $q\in\mathcal{P}$ be the point diametrically opposite $p$ on the unit circle. The point $p$ is a farthest neighbor of $q$, with $\|\pi(q,p)\|=2$. Among $P\setminus\{p\}$, the farthest points from $q$ are the neighbors of $p$ around the circle. For $n=2$, the clockwise and counterclockwise neighbors are the same point. The angle at the origin between $q$ and either neighbor is $\pi-2\pi/n$. Therefore,
\begin{align*}
\max_{c\in C}\|\pi(q,c)\|
&\leq\max_{c\in P\setminus\{p\}}\|\pi(q,c)\| \tag*{($C\subseteq P\setminus\{p\}$)}\\
&=2\sin\left(\frac{\pi-2\pi/n}{2}\right)\\
&=2\cos(\pi/n) \tag*{($\sin(\pi/2-x)=\cos x$)}\\
&=2-4\sin^2\left(\frac{\pi}{2n}\right) \tag*{($\cos x=1-2\sin^2(x/2)$)}\\
&\leq2-\frac{4}{n^2} \tag*{($\sin(\pi/(2n))\geq1/n$ by concavity)}\\
&\leq2-4\varepsilon \tag*{($n\leq1/\sqrt{\varepsilon}$)}\\
&=2(1-2\varepsilon)\\
&<2(1-\varepsilon) \tag*{($\varepsilon>0$)}\\
&=(1-\varepsilon)\|\pi(q,p)\|
\end{align*}
This contradicts the coreset guarantee at $q$. Thus, every input point must belong to $C$.
\end{proof}

Since $1/\sqrt{\varepsilon}\geq2$, we have $|P|=\lfloor1/\sqrt{\varepsilon}\rfloor\geq1/(2\sqrt{\varepsilon})$. Hence every coreset for this instance has $\Omega(\varepsilon^{-1/2})$ points, matching the upper bound in order.

\bibliographystyle{plainurl}
\bibliography{refs}

\section{AI Statement}
The idea of adapting the Euclidean projection argument to the polygon’s geodesic metric using its Hadamard space structure was generated by AI (GPT-Astra 6). We verified this idea and refined it into the construction presented in this paper.

\clearpage
\appendix
\section{Appendix}
\begin{lemma}
\label{lem:polygon-hadamard}
The closed region $\mathcal P$ bounded by a simple polygon, equipped with its geodesic distance, is a Hadamard space.
\end{lemma}

\begin{proof}
We apply Theorem~A of Ricks~\cite{ricks} with curvature parameter $\kappa=0$. The region $\mathcal P$ is closed by definition. Since its boundary is a simple polygon, $\mathcal P$ is homeomorphic to a closed disk and is therefore simply connected. Any two points of $\mathcal P$ can be joined by a polygonal path contained in $\mathcal P$, for example by connecting them through a triangulation of the polygon. Such a path has finite Euclidean length. Thus $\mathcal P$ satisfies all the hypotheses of Ricks's theorem.

It follows that $\mathcal P$, equipped with its induced path metric, is a complete $\mathrm{CAT}(0)$ space. This metric is precisely the geodesic distance $\|\pi(u,v)\|$. Hence $\mathcal P$ is a Hadamard space.
\end{proof}

\end{document}